\documentclass[journal,twoside]{IEEEtran}
\usepackage{cite}
\usepackage{amsmath,amssymb,amsfonts}
\IfFileExists{algorithmic.sty}{\usepackage{algorithmic}}{}
\usepackage{graphicx}
\IfFileExists{algorithm.sty}{\usepackage{algorithm}}{}
\IfFileExists{kvdefinekeys.sty}{\usepackage{hyperref}}{\usepackage{url}}
\usepackage{textcomp}
\usepackage{booktabs}
\usepackage{tabularx}
\usepackage{array}
\providecommand{\tightlist}{\setlength{\itemsep}{0pt}\setlength{\parskip}{0pt}}

\begin{document}
\title{A Surgeon-Defined Visual State Framework for Automated Suture Tightening}
\author{Cheng Huang†, Li Li†, Qingyang Cheng, Zeng Kuang, Zhijie Zhao, Li Lin\textsuperscript{*}, Gang Chai\textsuperscript{*}, and Yanping Lin\textsuperscript{*}\thanks{Cheng Huang, Zeng Kuang, and Yanping Lin are with the Institute of Biomedical Manufacturing and Life Quality Engineering, School of Mechanical Engineering, Shanghai Jiao Tong University, Shanghai 200240, China (e-mail: hc0126@sjtu.edu.cn; zeng.kuang@sjtu.edu.cn; yanping.lin@sjtu.edu.cn).}\thanks{Li Li, Zhijie Zhao, Li Lin, and Gang Chai are with the Department of Plastic and Reconstructive Surgery, Shanghai Ninth People's Hospital, School of Medicine, Shanghai Jiao Tong University, 639 Zhi Zao Ju Rd, Shanghai 200011, China (e-mail: 2201180274@sjtu.edu.cn; zhaozhijie@sjtu.edu.cn; linli991@sjtu.edu.cn; chaig1081@sh9hospital.org.cn).}\thanks{Qingyang Cheng is with the SJTU Paris Elite Institute of Technology (SPEIT), Shanghai Jiao Tong University, Shanghai 200240, China (e-mail: andy20210227@sjtu.edu.cn).}\thanks{This work was supported by the National Natural Science Foundation of China (82372548, 82301158), Shanghai Jiao Tong University Biomedical Engineering Interdisciplinary Youth Fund (YG2026QNA36), and Key Laboratory of Biomedical Engineering of Hainan Province (BME20250005).}\\}
\maketitle

\begin{abstract}
Appropriate suture tightening should achieve close wound-edge contact while avoiding excessive tissue compression. Recent autonomous suturing systems rely on force sensors or visual force estimation to guide tightening. Suture force alone is unreliable because its relation to appropriate apposition varies across individuals, tissues, and wound morphologies. We assessed suture-tightening status directly from wound appearance and formalized surgeons' judgments of wound-edge apposition, suture embedding, and local tissue morphology into six ordered states. We constructed the Rabbit Skin Suture Tightening State Dataset (RSST, 30,282 frames from 583 sequences across five rabbits, with three-surgeon annotation and ICC=0.888) and trained a Visual Apposition Quality Assessment (VAQA) network combining frame-level regression, classification, ordinal features, and temporal modeling. On an independent in vivo test set of 91 records from four held-out rabbits, VAQA achieved QWK 0.9653, accuracy 86.29\%, macro recall 80.35\%, and MAE 0.138. States progressed sequentially along a J-shaped force-displacement response. Appropriate apposition occupied the shallow-to-steep transition; adjacent states showed substantial force and stiffness overlap. To validate the framework for control, a proportional-derivative controller using VAQA score as feedback regulated traction toward four target states; among these, all 16 trials targeting appropriate apposition met the control criterion. This study demonstrates that surgeon-defined visual states can be formalized, recognized computationally, and used for robotic traction control.
\end{abstract}


\section{Introduction}\label{introduction}

Suture tightening determines wound-closure outcomes. Insufficient tightening leaves gaps between wound edges, increasing risks of infection, impaired healing, and scar formation. Excessive tightening can impair local perfusion, deform tissue, and cause injury \cite{ref1,ref2}. Existing automated tightening methods primarily rely on force sensors to directly measure suture tension, or use visual methods to estimate force from tissue deformation. However, binary endpoint labels and fixed force thresholds cannot describe the intermediate states during the tightening process or provide state-specific signals for traction control. Appropriate suture tightening in autonomous robotic suturing remains unsolved.

In the field of automated suturing, researchers have made progress in needle-motion planning, suture tracking, deformable-tissue manipulation, and integrated autonomous platforms. Jackson and Çavuşoğlu \cite{ref3} derived needle paths from surgeons' insertion strategies. Iyer et al.~\cite{ref4} developed a single-arm automated suturing system. Sen et al.~\cite{ref5} automated multi-throw multilateral suturing through sequential optimization. Jackson et al.~\cite{ref6} tracked suture threads with B-spline curves during real-time deformation. Pedram et al.~\cite{ref7} used Q-learning for indirect manipulation of deformable tissues. The Smart Tissue Autonomous Robot (STAR) integrates tissue imaging and tracking, surgical planning, and adaptive control \cite{ref8}. STAR has completed laparoscopic small-bowel anastomosis in phantom and porcine models, demonstrating closed-loop tissue tracking and suture-path correction throughout the procedure. These systems have automated needle planning, suture tracking, and tissue manipulation, but their designs focus on overall motion control and do not evaluate or provide feedback on wound-edge state changes during individual tightening actions.

For tightening control, existing methods use force sensors to directly measure suture tension, or use visual methods to estimate force from tissue deformation and robot motion. Aviles et al.~\cite{ref9} estimated interaction forces from three-dimensional tissue-surface deformation. Gao et al.~\cite{ref10} combined RGB images with point clouds to model deformation-force temporal relations. Jung et al.~\cite{ref11} estimated suture traction force from surgical images and robot pose. Murcia-Gomez et al.~\cite{ref12} improved cross-platform visual force estimation through dataset mixing. Xue et al.~\cite{ref13} encoded a preset opening force into a slipknot; at that force, the knot releases, robot vision detects the event, and traction stops without electronic force sensors. The system was validated in silicone models and in vivo porcine-colon repair, demonstrating force-triggered stopping through mechanical encoding and visual detection. However, tissue type, individual characteristics, and wound morphology alter the relation between appropriate tension and wound-edge appearance \cite{ref14,ref15}. The same force produces different degrees of edge contact, alignment, and tissue compression. Retrospective quality classifiers \cite{ref20} label final outcomes but do not represent ordered intermediate states during execution.

Our central question is: can tightening states be defined directly from wound surface observations, without relying on force or force estimation? We formalized surgeons' assessments of wound-edge contact, alignment, suture embedding, and local tissue morphology into six ordered states, constructed RSST, and trained VAQA to output discrete states and continuous scores. We validated the framework through multi-surgeon annotation (ICC=0.888), computational recognition on independent rabbits (QWK 0.9653), visual-mechanical coupling analysis, and closed-loop feedback control (100\% success at clinically appropriate tightening). Figure 1 summarizes the overall workflow: surgeon-defined states are instantiated in RSST, recognized by VAQA, related to mechanical response, and used for closed-loop control.

\begin{figure*}[!t]
\centering
\includegraphics[width=\textwidth]{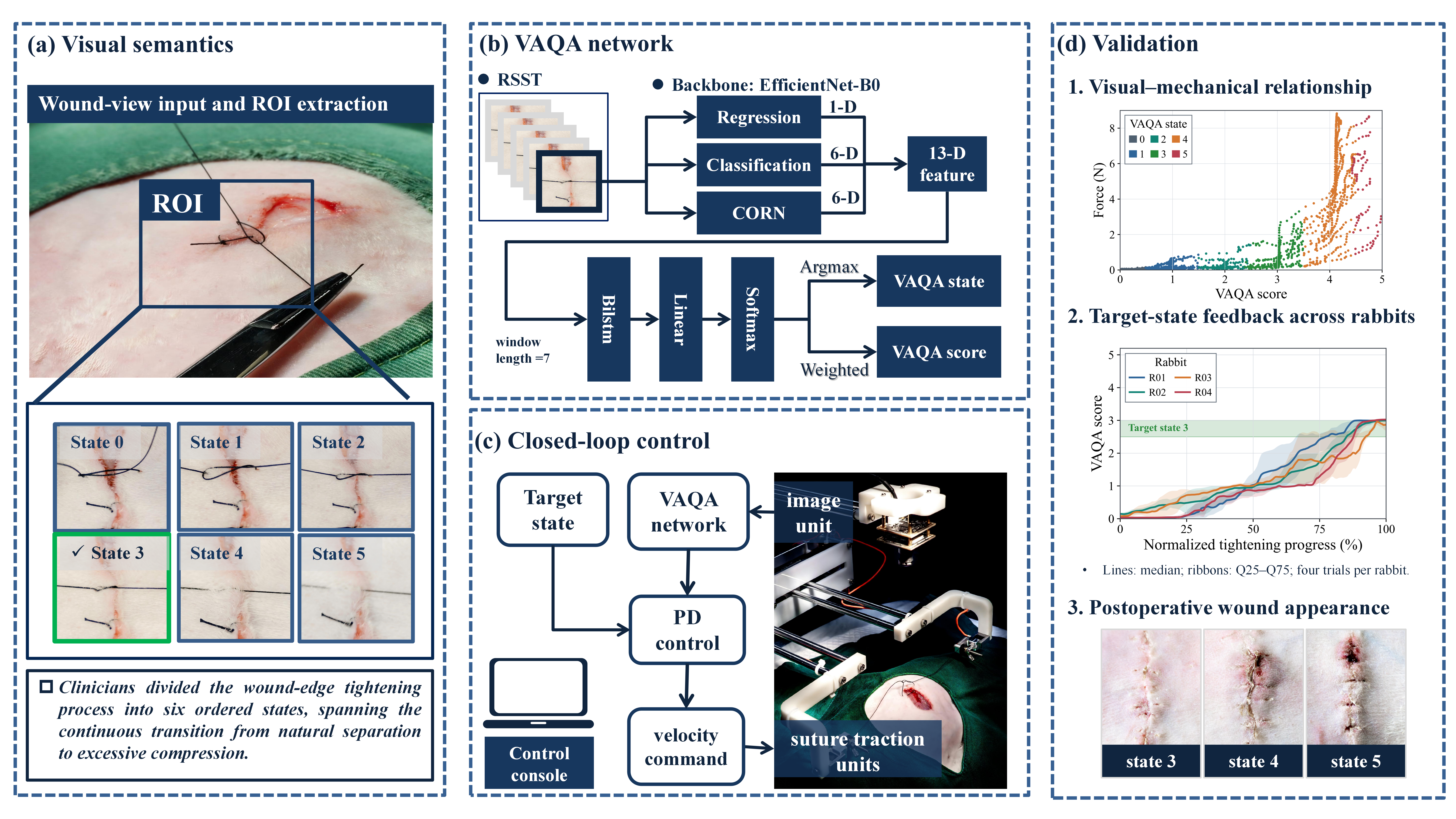}
\caption{VAQA workflow. \textbf{a,} Six surgeon-defined states organize wound observations; state 3 denotes appropriate apposition. \textbf{b,} VAQA combines regression, classification, and ordinal features with temporal modeling. \textbf{c,} PD controller converts VAQA score error into velocity commands. \textbf{d,} Validation includes visual-mechanical analysis, feedback regulation, and postoperative observation.}
\label{fig:1}
\end{figure*}

The main contributions are:

\begin{itemize}
\tightlist
\item
  We formalized surgeons' visual assessment of suture tightening into six ordered states, constructed RSST (30,282 frames from 583 sequences, three-surgeon annotation with ICC=0.888), and implemented the framework computationally as VAQA. Recognition was evaluated on RSST and an independent in vivo test set from four held-out rabbits.
\item
  We examined visual-mechanical relations during in vivo constant-speed suture traction. Samples assigned to visual states occurred sequentially along the overall force-displacement response. Force and local apparent stiffness varied within each state and overlapped between adjacent states, confirming that morphological assessment adapts to tissue variation in ways that fixed mechanical thresholds cannot.
\item
  We used a proportional-derivative controller with VAQA score as feedback to regulate traction toward specified visual states. All trials targeting appropriate apposition met the control target, demonstrating that the framework supports feedback control.
\end{itemize}

\section{Related Work}\label{related-work}

\subsection{Autonomous Suturing and Tightening Assessment}\label{autonomous-suturing-and-tightening-assessment}

Autonomous suturing methods use different feedback variables at different procedural stages. Needle-planning and execution methods regulate needle pose and puncture paths {[}3-5{]}, while suture-tracking and tissue-manipulation methods update suture geometry or tissue configuration \cite{ref6,ref7}. STAR integrates tissue tracking, surgical planning, and adaptive control to complete laparoscopic anastomosis \cite{ref8}. These systems focus on execution-level feedback variables.

\subsection{Vision-Guided Soft-Tissue Manipulation}\label{vision-guided-soft-tissue-manipulation}

Tightening control methods include direct force measurement and visual force estimation. Force sensors provide direct tension measurements, while visual methods estimate force from tissue deformation, surgical images, and robot pose {[}9-12{]}. Xue et al.~\cite{ref13} encoded a preset force into a slipknot; visual detection of knot opening triggers stopping. These methods use force or force estimates as control targets. However, tissue variability means the same force can correspond to different wound-edge states \cite{ref14,ref15}.

\subsection{Surgical State and Quality Assessment Systems}\label{surgical-state-and-quality-assessment-systems}

Surgical video analysis methods support skill assessment and quality classification. Goldbraikh et al.~\cite{ref17} assessed suturing skills from video, Luongo et al.~\cite{ref18} recognized suturing gestures, and Kuo et al.~\cite{ref19} evaluated skills and post-suturing wound state. Another line of work classifies post-suturing images into quality categories \cite{ref20}. These methods operate retrospectively and do not guide tightening during execution.

\subsection{Ordinal Learning and Temporal Modeling of Surgical Videos}\label{ordinal-learning-and-temporal-modeling-of-surgical-videos}

Ordinal regression methods preserve ranking structure for ordered classes. Cao et al.~\cite{ref21} developed CORN for age estimation, and Shi et al.~\cite{ref22} extended deep ordinal regression to maintain rank consistency. Temporal modeling methods aggregate frame-level features for surgical phase recognition \cite{ref23}.

Existing methods have three limitations. First, autonomous suturing systems focus on execution-level feedback variables (needle pose, suture geometry, tissue position) and do not assess wound-edge states during individual tightening actions. Second, tightening control methods use force or force estimates as targets, but tissue variability means the same force can correspond to different wound-edge states. Third, existing video analysis methods operate retrospectively and do not provide feedback during execution.

\section{Methods}\label{methods}

\subsection{State Definitions and Dataset Construction}\label{state-definitions-and-dataset-construction}

We defined six ordered states based on observable wound morphology: natural separation (state 0), edge approach (1), initial apposition (2), appropriate apposition (3), overly tight (4), and excessively tight (5). Table I presents the complete definitions. Three plastic surgeons and robotics engineers iteratively refined these definitions through representative-video review and boundary clarification. Three surgeons independently annotated RSST frames (ICC=0.888 \cite{ref24}) and jointly reviewed disagreements to produce consensus training labels. State 3 (appropriate apposition) was identified as the clinical target based on surgeons' experience in reconstructive surgery.

\begin{table}[!t]
\centering
\caption{Definitions of the six suture-tightening states}
\label{tab:i}
\footnotesize
\setlength{\tabcolsep}{3pt}
\renewcommand{\arraystretch}{1.08}
\begin{tabularx}{\columnwidth}{@{}c l >{\raggedright\arraybackslash}X@{}}
\toprule
\textbf{State} & \textbf{Name} & \textbf{Main visual observations} \\
\midrule
0 & Natural separation & Unloaded suture; wound edges naturally separated \\
\addlinespace[\baselineskip]
1 & Edge approach & Progressive suture straightening; wound edges approaching \\
\addlinespace[\baselineskip]
2 & Initial apposition & Initial edge contact; incomplete contact and alignment \\
\addlinespace[\baselineskip]
3 & Appropriate apposition & Edge contact and alignment; mild suture embedding; no marked indentation or abnormal deformation \\
\addlinespace[\baselineskip]
4 & Overly tight & Increased suture embedding and local deformation; visible tissue compression \\
\addlinespace[\baselineskip]
5 & Excessively tight & Deep suture embedding; marked local indentation and tissue deformation \\
\bottomrule
\end{tabularx}
\end{table}

\textbf{RSST.} RSST was constructed from five rabbits with varied wound shapes and suture spacing. The dataset contains 30,282 frames from 583 sequences, distributed across six states (state 0: 4,618; 1: 5,791; 2: 5,109; 3: 6,031; 4: 4,513; 5: 3,220). Each frame is paired with surgeon-assigned state labels. Ten-fold cross-validation used a 7:2:1 train-validation-test split, keeping all frames from one sequence in the same subset.

\textbf{Independent in vivo test set.} Four additional rabbits were used to construct the independent test set. Standardized dorsal incisions were closed with interrupted sutures. The set includes 91 records (10,327 frames): 16 manual-tightening, 16 constant-speed, and 59 PD-feedback records. None was used for training or validation.

\textbf{Transfer dataset.} Twenty-three wounds in ex vivo porcine liver produced 188 sequences (8,899 frames) with the same six-level annotation. State distribution: 0: 473; 1: 743; 2: 3,501; 3: 2,083; 4: 1,066; 5: 1,033 frames.

This study was not exempt from ethics review and was not a clinical trial. All in vivo rabbit experiments were approved by the Animal Welfare and Ethics Review of Shanghai Jiao Tong University Practice Co., Ltd.~(Approval No. JDLL-R-20260730(3); approval date: July 30, 2026) and conducted in accordance with the approved protocol. Transfer experiments used commercially procured ex vivo porcine liver and involved no additional live-animal experiments.

\subsection{VAQA Network and Training}\label{vaqa-network-and-training}

Three independent EfficientNet-B0 branches process each $320\times320$ wound-region image. They output one regression value, six-class probabilities, and five CORN conditional probabilities converted into six-state probabilities, respectively. Concatenating the regression value and the two six-state probability vectors gives a 13-dimensional frame-level feature $z_t$.

A three-layer BiLSTM (32 hidden units per layer; dropout 0.5) processes $[z_{t-6},\ldots,z_t]$, using only the current and preceding six frames. Windows remain within traction sequences; missing initial positions repeat the first frame with a zero mask. The temporal model outputs six-state probabilities $p_{t,k}^{temp}$. The discrete VAQA state is defined by the class with the highest probability. The continuous VAQA score is calculated as the probability-weighted state index and is used for control:

\[\hat s_t=\sum_{k=0}^{5}k\,p_{t,k}^{temp}.\]

Training proceeded in two stages within each cross-validation fold. The frame-level branches were trained with mean squared error, six-class cross-entropy, and CORN ordinal loss, respectively, then frozen to generate features for temporal training. Only training-set images or features updated model parameters; validation data guided model selection, and test data were reserved for evaluation. Both stages used Adam, with batch sizes of 16/64 and initial learning rates of $5\times10^{-4}$/0.001 for frame-level/temporal models. Training ran for up to 40 epochs, stopping after five epochs without validation improvement. Training images underwent random-scale cropping and horizontal flipping; validation and test images used fixed resizing and ImageNet normalization.

RSST ten-fold cross-validation assessed generalization to unseen sequences using quadratic weighted kappa (QWK), accuracy, macro-averaged recall, and mean absolute error (MAE). RSST 95\% confidence intervals were estimated from 1,000 sequence-level cluster bootstrap replicates.

\subsection{Experimental Platform}\label{experimental-platform}

The in vivo platform (Fig. 2) integrates bilateral traction, force sensing, and imaging. A gripper controls suture tension via an XZ precision stage. A 2K color RGB camera captures images at 30 Hz. Bilateral tension sensors (range 0--30 N, resolution 0.1\%) record suture forces. Force, displacement, and images are temporally synchronized with \textless5 ms jitter.

\begin{figure}[!t]
\centering
\includegraphics[width=\columnwidth]{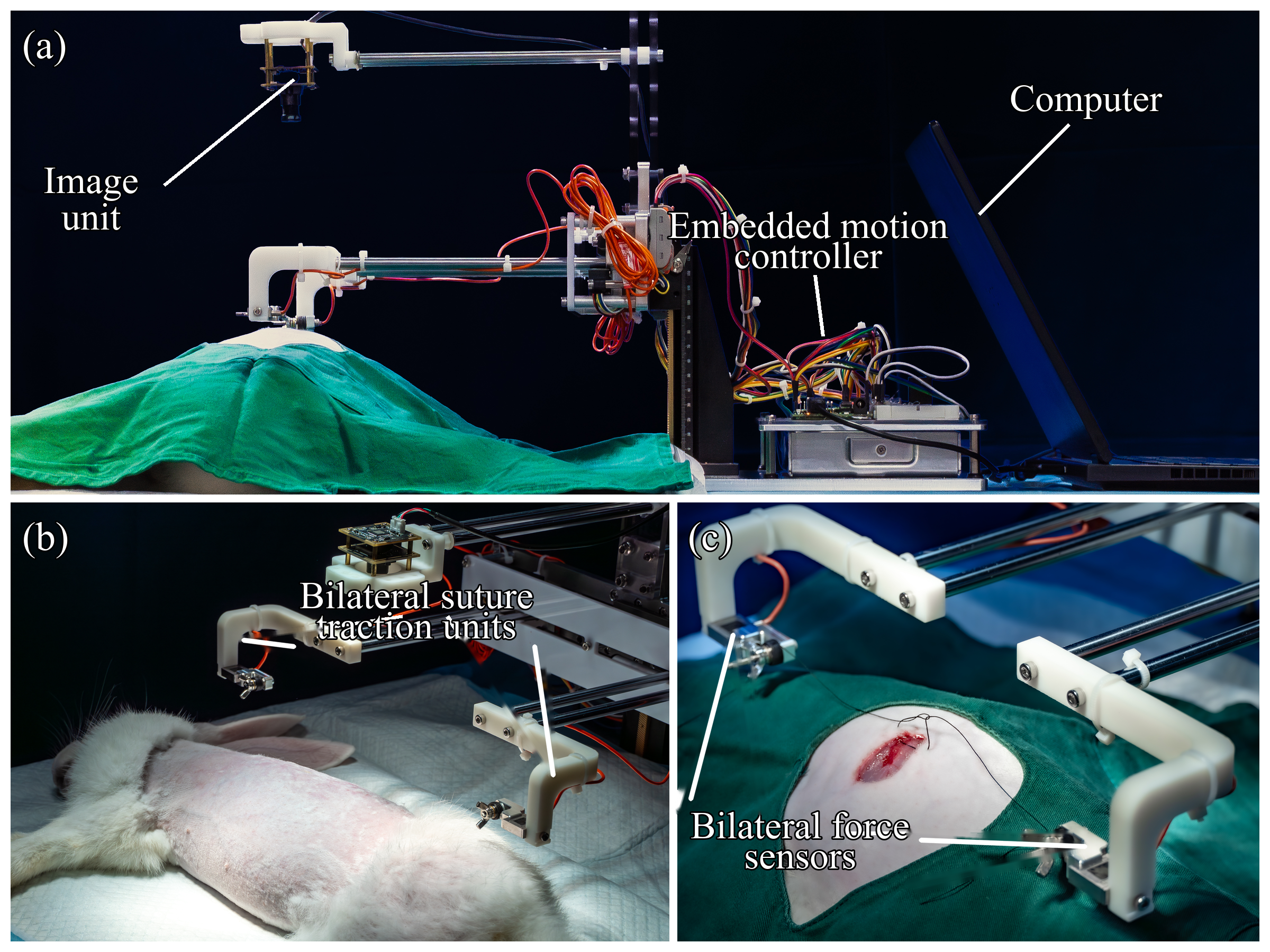}
\caption{Experimental platform. The platform integrates bilateral traction, force sensing, and synchronized imaging.}
\label{fig:2}
\end{figure}

VAQA was trained on RSST then frozen for testing and deployment. During online control, VAQA processes images at 5 Hz and outputs continuous scores for feedback control.

\subsection{Closed-Loop Control}\label{closed-loop-control}

A proportional-derivative controller regulated traction based on VAQA score error. Target intervals were defined as state 2: 1.5-2.0, state 3: 2.5-3.0, state 4: 3.5-4.0, state 5: 4.5-5.0. A trial succeeded when the score converged to the target band without sustained overshoot or oscillation. Force was monitored for safety (10 N threshold).

\subsection{Data Analysis}\label{data-analysis}

\textbf{Signal zeroing and synchronization.} The first 20 force-sensor samples after the start of each record were used to estimate the baseline for each sensor. The median baseline was subtracted from each raw channel to obtain baseline-corrected forces \(F_1\) and \(F_2\). Suture force was defined as the mean of the absolute baseline-corrected values, \(F=(|F_1|+|F_2|)/2\). Force, displacement, and VAQA data used the same record clock.

\textbf{Normalized response.} Normalization was used only to plot the across-trajectory response. For each trajectory, displacement was linearly scaled using its 1st and 99th percentiles and suture force using its 5th and 95th percentiles. The across-trajectory median and empirical interval were then calculated on a common displacement grid.

\textbf{Local apparent stiffness.} Local apparent stiffness was defined as the local force-displacement slope near the displacement corresponding to each VAQA score. The effective displacement range \(L\) was first defined by the 1\%-99\% percentiles of the loading-branch displacement. A sliding window of width \(L/10\) was then centered at the displacement corresponding to each score, and the raw high-frequency force-displacement samples were fitted by

\[F=a+k_{app}x\quad(4)\]

where \(a\) is the intercept of the local linear fit, \(F\) is the baseline-corrected suture force, \(x\) is traction displacement, and \(k_{app}\) is local apparent stiffness.

\section{Results}\label{results}

\subsection{Model Performance and Validation}\label{model-performance-and-validation}

\textbf{RSST state recognition.} On the RSST test frames, VAQA achieved QWK 0.9360 (95\% CI, 0.9309-0.9409), accuracy 75.13\%, and MAE 0.2744 (Table III, complete VAQA row). The confusion matrix (Table II) shows that predictions concentrated along the diagonal, with most errors occurring between adjacent states. Endpoint states (0 and 5) showed higher confusion toward inner neighbors (0→1: 19.58\%, 5→4: 23.39\%) than inner states showed toward endpoints.

\begin{table}[!t]
\centering
\caption{RSST test set confusion matrix (row-normalized, \%)}
\label{tab:ii}
\scriptsize
\setlength{\tabcolsep}{1.5pt}
\renewcommand{\arraystretch}{1.08}
\begin{tabularx}{\columnwidth}{@{}l *{6}{>{\centering\arraybackslash}X}@{}}
\toprule
 & \multicolumn{6}{c}{\textbf{VAQA state}} \\
\cmidrule(lr){2-7}
\textbf{Reference state} & \textbf{0} & \textbf{1} & \textbf{2} & \textbf{3} & \textbf{4} & \textbf{5} \\
\midrule
0 & \textbf{76.83} & 19.58 & 3.46 & 0.02 & 0.06 & 0.04 \\
1 & 8.67 & \textbf{76.86} & 13.78 & 0.62 & 0.07 & 0.00 \\
2 & 1.74 & 11.00 & \textbf{74.51} & 11.38 & 1.21 & 0.16 \\
3 & 0.00 & 0.35 & 12.44 & \textbf{74.38} & 12.29 & 0.55 \\
4 & 0.00 & 0.04 & 0.64 & 15.11 & \textbf{72.99} & 11.21 \\
5 & 0.00 & 0.00 & 0.28 & 1.18 & 23.39 & \textbf{75.16} \\
\bottomrule
\end{tabularx}
\end{table}

\textbf{Transfer experiment.} Directly applying the rabbit-skin model to ex vivo porcine-liver images (188 sequences, 8,899 frames) yielded 26.06\% accuracy, indicating substantial domain shift. Fine-tuning with porcine-liver annotations increased accuracy to 69.24\%. This result demonstrates transferability of the state framework across tissue types and characterizes adaptation to porcine tissue. The six-level state structure and visual criteria (edge contact, alignment, embedding, deformation) transferred without modification, but recognizers required tissue-specific training due to differences in color, texture, and mechanical properties.

\textbf{Model composition and ablation.} Table III presents ablation results for model composition, input regions, and backbones. Combining regression, classification, ordinal features, and temporal aggregation produced the best performance. Temporal aggregation increased QWK by 0.0037 (95\% CI, 0.0020--0.0055; \emph{p}=0.002) and accuracy by 1.30 percentage points.

\textbf{Input-region comparison.} Wound-region input (the complete wound area including suture, wound edges, and surrounding tissue) outperformed wound-plus-suture input (separate inputs for wound region and suture region) and local-suture input (a small patch centered on the suture). The wound-region result indicates that full morphological context supports state recognition better than suture appearance alone.

\textbf{Backbone comparison.} EfficientNet-B1 achieved the best balance among tested backbones: QWK 0.9311 (vs B0: 0.9293, +0.0018) with 7.8M parameters (vs B0: 5.3M), outperforming heavier architectures including ResNet-50 (24.6M parameters, QWK 0.9241) and matching the performance of the larger EfficientNet-B2 (9.1M parameters, QWK 0.9292) with fewer parameters.

\begin{table}[!t]
\centering
\caption{Ablation of model composition, input regions, and backbones}
\label{tab:iii}
\scriptsize
\setlength{\tabcolsep}{2.0pt}
\renewcommand{\arraystretch}{1.08}
\begin{tabularx}{\columnwidth}{@{}l *{3}{>{\centering\arraybackslash}X}@{}}
\toprule
\textbf{Configuration} & \textbf{QWK\(\uparrow\)} & \textbf{Accuracy\(\uparrow\)} & \textbf{Macro Recall\(\uparrow\)} \\
\midrule
\emph{Model composition} &  &  &  \\
Regression & 0.9274 & 71.95\% & 71.96\% \\
Classification & 0.9198 & 70.89\% & 70.59\% \\
Ordinal & 0.9210 & 71.39\% & 71.43\% \\
State fusion & 0.9323 & 73.83\% & 73.93\% \\
\midrule
\textbf{VAQA (complete)} & \textbf{0.9360} & \textbf{75.13\%} & \textbf{75.12\%} \\
\midrule
\emph{Input region} &  &  &  \\
\midrule
\textbf{Wound region} & \textbf{0.9287} & \textbf{72.12\%} & \textbf{71.72\%} \\
Wound + suture & 0.9105 & 67.79\% & 67.35\% \\
Local suture & 0.8612 & 60.42\% & 59.39\% \\
\midrule
\emph{Backbone} &  &  &  \\
EfficientNet-B0 & 0.9293 & 72.19\% & 71.87\% \\
\midrule
\textbf{EfficientNet-B1} & \textbf{0.9311} & \textbf{72.97\%} & \textbf{72.77\%} \\
EfficientNet-B2 & 0.9292 & 72.55\% & 72.30\% \\
ResNet-50 & 0.9241 & 70.80\% & 70.05\% \\
MobileNetV3-Small & 0.9157 & 67.69\% & 67.14\% \\
Swin-Tiny & 0.7996 & 51.86\% & 50.32\% \\
\bottomrule
\end{tabularx}
\end{table}

\emph{Model composition used full 10-fold cross-validation. Input region and backbone ablations used folds 0, 2, 4, 6, 8 to assess performance trends.}

\textbf{Independent in vivo test.} Across 91 independent in vivo records from four held-out rabbits (10,327 frames total), VAQA achieved QWK 0.9653 (95\% CI, 0.9631-0.9675), accuracy 86.29\%, macro recall 80.35\%, and MAE 0.1380 (Table IV). Performance remained consistent across rabbits (QWK range: 0.9627-0.9688, overlapping 95\% CIs). Manual tightening trials achieved the highest accuracy (87.32\%, 568 frames) and macro recall (84.89\%), while constant-speed trials showed higher QWK (0.9706, 2,148 frames), likely due to more uniform state distribution during continuous traction.

\begin{table}[!t]
\centering
\caption{VAQA recognition on independent in vivo test set}
\label{tab:iv}
\footnotesize
\setlength{\tabcolsep}{1.5pt}
\renewcommand{\arraystretch}{1.08}
\begin{tabularx}{\columnwidth}{@{}l *{5}{>{\centering\arraybackslash}X}@{}}
\toprule
\textbf{Experiment} & \textbf{Frames} & \textbf{QWK} & \textbf{Accuracy} & \textbf{\shortstack{Macro\\recall}} & \textbf{MAE} \\
\midrule
Manual & 568 & 0.9611 & 87.32\% & 84.89\% & 0.130 \\
Constant speed & 2,148 & 0.9706 & 84.31\% & 79.79\% & 0.158 \\
PD feedback & 7,611 & 0.9606 & 86.77\% & 81.48\% & 0.133 \\
All & 10,327 & 0.9653 & 86.29\% & 80.35\% & 0.138 \\
\bottomrule
\end{tabularx}
\end{table}

\subsection{Visual-Mechanical Relations During Constant-Speed Traction}\label{visual-mechanical-relations-during-constant-speed-traction}

All 16 constant-speed trajectories exhibited J-shaped force--displacement responses with varying magnitude and inflection location (Fig. 3a). When normalized to a common scale, samples assigned to the six visual states appeared sequentially along the median response, with appropriate apposition (state 3) located near the transition where slope increased from low to high (Fig. 3b).

\begin{figure}[!t]
\centering
\includegraphics[width=\columnwidth]{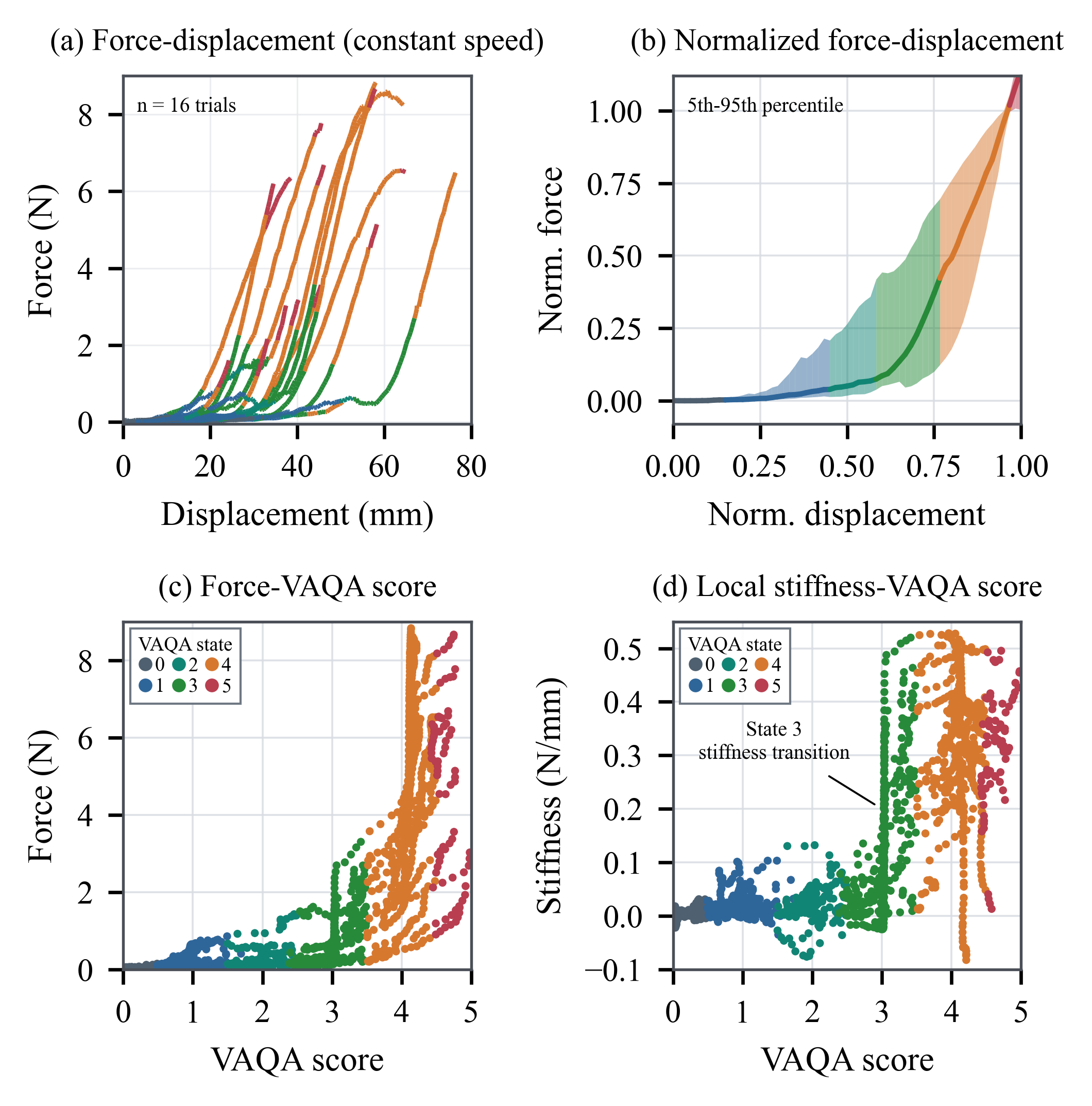}
\caption{Visual states and mechanical responses. \textbf{a,} Representative trajectory. \textbf{b,} Normalized response across 16 trajectories. \textbf{c,} Force progression. \textbf{d,} Stiffness progression.}
\label{fig:3}
\end{figure}

Time, displacement, suture force, and local apparent stiffness all increased with VAQA state (Table V; Fig. 3c--d). States 0--2 occupied low-force, low-stiffness regions. State 3 spanned the transition where slope increased from low to high, corresponding to edge contact without excessive compression. States 4--5 emerged at higher loads with substantially increased force (\textgreater3 N) and stiffness (\textgreater0.29 N/mm). Distributions remained broad within each state and overlapped between adjacent states (Table V). For example, state 2 force (mean±SD: 0.288±0.283 N) and state 3 force (0.613±0.408 N) showed overlapping ranges, as did their stiffness values (state 2: 0.0209±0.0328 N/mm; state 3: 0.1270±0.0919 N/mm). Consequently, a visual state encompasses different mechanical values, while similar force or stiffness values occur across different states.

\begin{table}[!t]
\centering
\caption{Time and mechanical measurements by VAQA state during constant-speed traction}
\label{tab:v}
\footnotesize
\setlength{\tabcolsep}{3pt}
\renewcommand{\arraystretch}{1.08}
\begin{tabularx}{\columnwidth}{@{}*{5}{>{\centering\arraybackslash}X}@{}}
\toprule
\textbf{\shortstack{VAQA\\state}} & \textbf{\shortstack{Time\\(s)}} & \textbf{\shortstack{Dis.\\(mm)}} & \textbf{\shortstack{Force\\(N)}} & \textbf{\shortstack{Stiffness\\(N/mm)}} \\
\midrule
0 & 2.91 ± 2.15 & 5.66 ± 4.33 & 0.013 ± 0.015 & 0.0006 ± 0.0053 \\
1 & 8.76 ± 4.57 & 17.33 ± 9.09 & 0.125 ± 0.108 & 0.0151 ± 0.0149 \\
2 & 13.00 ± 5.01 & 25.77 ± 9.96 & 0.288 ± 0.283 & 0.0209 ± 0.0328 \\
3 & 16.09 ± 5.71 & 31.91 ± 11.30 & 0.613 ± 0.408 & 0.1270 ± 0.0919 \\
4 & 21.14 ± 6.85 & 41.58 ± 13.25 & 3.387 ± 2.256 & 0.2997 ± 0.1170 \\
5 & 21.89 ± 6.31 & 42.79 ± 12.03 & 4.734 ± 2.395 & 0.3174 ± 0.1161 \\
\bottomrule
\end{tabularx}
\end{table}

\emph{Values are reported as mean ± standard deviation across trajectory-level medians.}

\subsection{VAQA Score as Feedback for Traction Control}\label{vaqa-score-as-feedback-for-traction-control}

Fifty of 59 VAQA-PD trials met control objectives. Success rates for target states 2, 3, 4, and 5 were 62.5\% (10/16), 100\% (16/16), 87.5\% (14/16), and 90.9\% (10/11), respectively (Fig. 4). Solid lines indicate successful trials; dashed lines indicate failures. Performance remained consistent across rabbits, with failures concentrated at target state 2.

\begin{figure*}[!t]
\centering
\includegraphics[width=\textwidth]{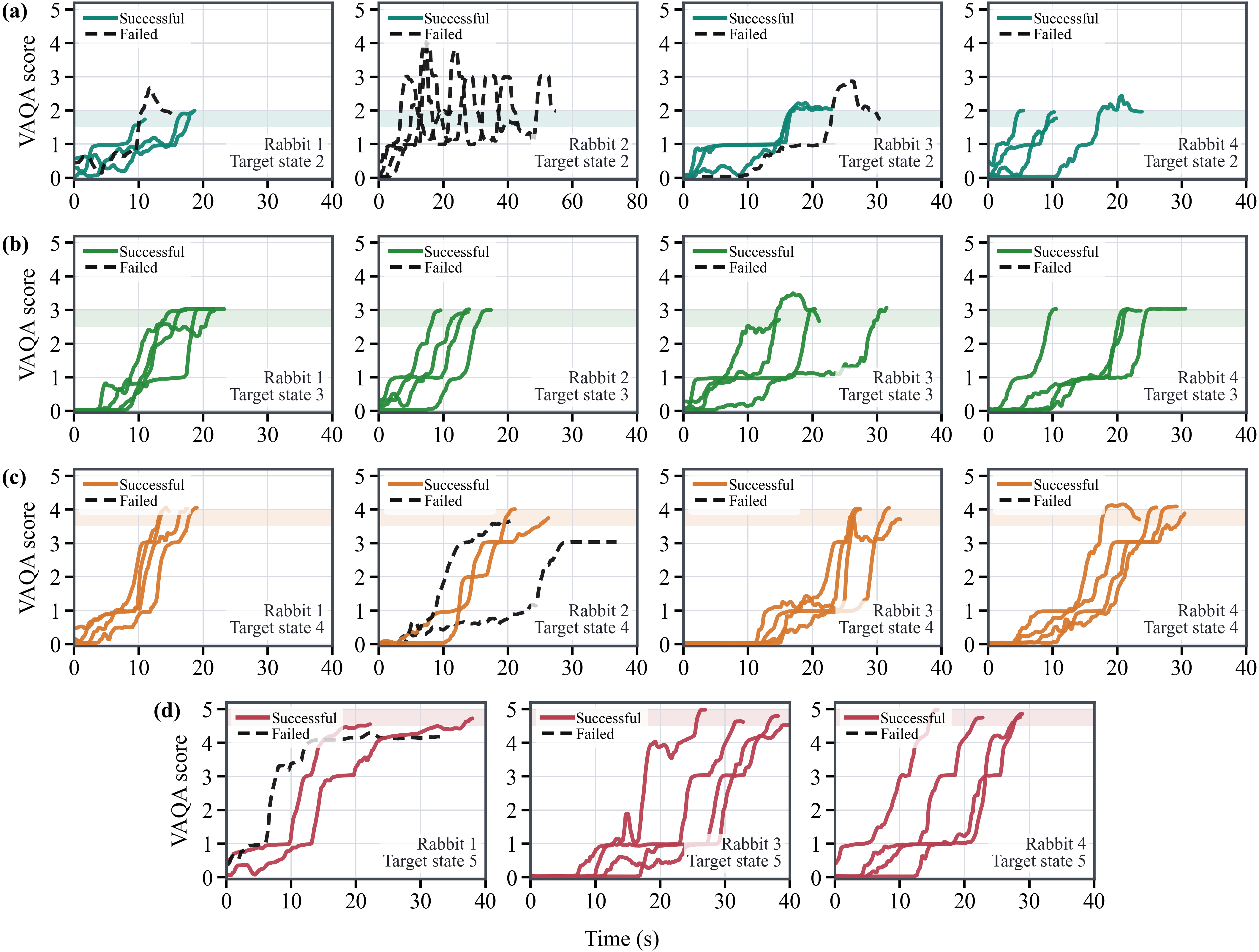}
\caption{VAQA-PD feedback trajectories. \textbf{a-d,} Target states 2, 3, 4, 5 (n=16, 16, 16, 11). Solid lines: successful trials; dashed lines: failures.}
\label{fig:4}
\end{figure*}

State 2 had the lowest success rate, with three overshoots, two oscillations, and one unstable response. The controller was tuned for state 3 (the clinical target); its fixed gains were not optimal for the lower-stiffness regime of state 2. State 3 achieved 100\% success, demonstrating reliable feedback control at the clinically relevant target. At all stopping positions, surgeon-assigned states matched VAQA target assignments.

\begin{figure}[!t]
\centering
\includegraphics[width=\columnwidth]{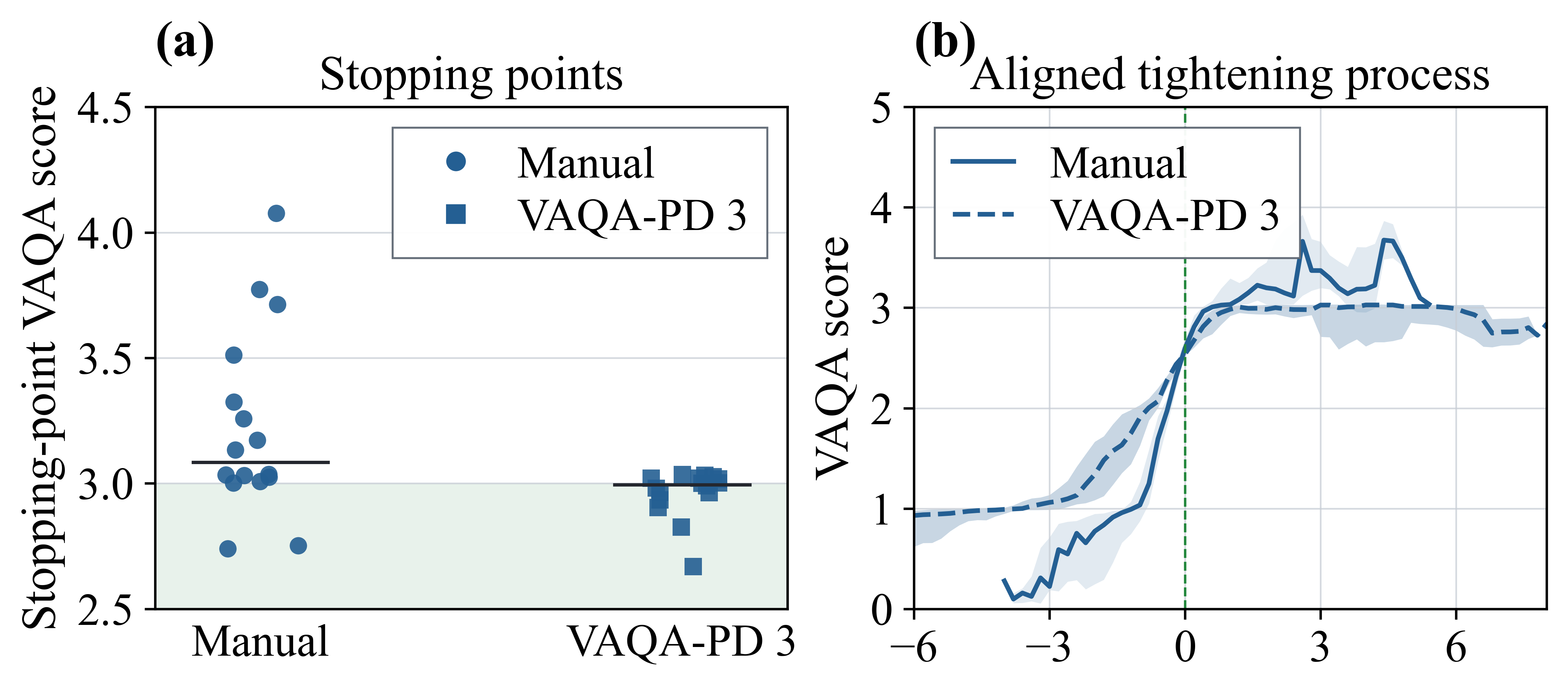}
\caption{Manual tightening vs VAQA-PD targeting state 3. Manual tightening (n=16) progressed faster with greater variability in stopping points, whereas VAQA-PD trajectories (n=16) converged consistently to the state-3 upper boundary despite slower convergence under the current fixed PD gains.}
\label{fig:5}
\end{figure}

\subsection{Wound Appearance on Postoperative Day 7}\label{wound-appearance-on-postoperative-day-7}

Postoperative day-7 wound appearance differed across tightening states (Fig. 6). In state 2, insufficient tightening left the wound edges incompletely apposed. After the rabbits regained consciousness, the edges tended to separate and bleed; prominent crusts formed, with abundant reparative tissue beneath them. State 3 wounds resembled manually tightened wounds: the edges were well aligned, without an obvious gap, dehiscence, or excessive reparative tissue. In states 4 and 5, greater local compression produced visible swelling and distinct suture indentations; induration was palpable around the wounds.

\begin{figure*}[!t]
\centering
\includegraphics[width=\textwidth]{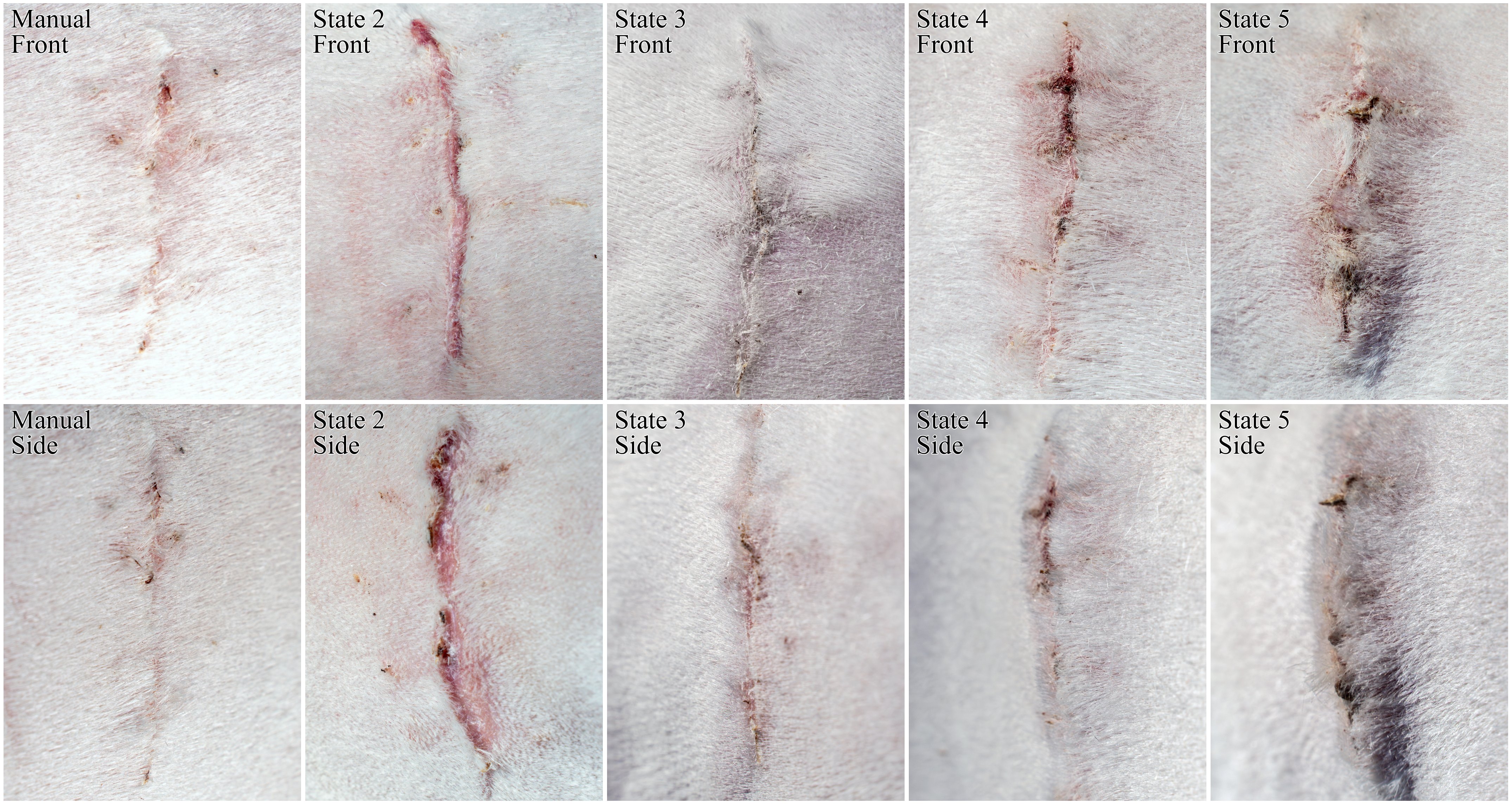}
\caption{Postoperative day-7 wound appearance.}
\label{fig:6}
\end{figure*}

\section{Discussion}\label{discussion}

\subsection{Visual State Assessment: Why and What}\label{visual-state-assessment-why-and-what}

Suture tightening assessment requires evaluating wound morphology---edge contact, alignment, tissue compression---that surgeons judge visually during manual closure. Force-based approaches attempt to infer these morphological states from mechanical measurements, but three limitations emerge: force varied within each visual state due to tissue properties and wound geometry (Table V), adjacent visual states showed overlapping force ranges, and force-displacement responses differed across individuals (Fig. 3a). Visual state assessment evaluates wound morphology directly from edge contact, alignment, suture embedding, and tissue compression.

The six ordered states formalize surgeons' visual assessment of wound-edge apposition, suture embedding, and local tissue morphology during tightening. Recognition errors concentrated between adjacent states, consistent with the gradual visual progression of the tightening process and the limited separation between neighboring morphological states. Endpoint states shifted toward inner neighbors more frequently than inner states shifted outward. Adjacent-state confusion is appropriate for a biological process without sharp boundaries.

Wound-region input outperformed local-suture input because suture appearance omits the primary assessment features---edge contact, alignment, and tissue deformation. Direct application to porcine-liver images produced low accuracy; retraining on target-tissue annotations substantially improved performance. The state definitions transferred to porcine liver without modification. The framework is based on observable morphological features and showed applicability across tissue types.

\subsection{State 3 as Appropriate Apposition: Visual, Mechanical, and Clinical Validation}\label{state-3-as-appropriate-apposition-visual-mechanical-and-clinical-validation}

Early traction moves skin toward the wound center with minimal tissue compression. Continued traction compresses tissue and creates the transition from low-force to high-force regimes. State 3 occupies this transition zone where edge contact is achieved with minimal compression---clinically, this represents sufficient apposition without tissue damage risk. Table V shows that state 3 corresponds to the mechanical transition where median force increased approximately 2-fold from state 2 (0.288 N → 0.613 N) and stiffness increased 6-fold (0.021 → 0.127 N/mm). This places appropriate apposition at the inflection between compliant repositioning and resistive compression---close edge contact without excessive compression.

Visual states capture wound morphology independently of force magnitude. Force varied within each state due to tissue properties, individual differences, wound geometry, and traction rate. Relaxation and elastic recoil reduced force after motion cessation while morphology remained stable. Stiffness exhibited similar path-dependence, with broader distributions at higher states.

Force and stiffness distributions overlapped substantially between adjacent states and varied across individuals (Fig. 3, Table V). No single mechanical threshold separates appropriate apposition from under- or over-tightening across different tissue properties and wound geometries. Adjacent states showed overlapping force ranges; preset thresholds cannot account for individual variation. Visual assessment evaluates morphology directly---edge contact, alignment, tissue compression---and adapts to individual tissue characteristics without requiring subject-specific calibration.

\subsection{Closed-Loop Control: From Visual Feedback to Robotic Regulation}\label{closed-loop-control-from-visual-feedback-to-robotic-regulation}

The VAQA score formed segmented plateaus with sharp transitions at state boundaries. Traction occasionally overshot during low-stiffness stages when states changed rapidly. High loads sometimes created unequal bilateral forces that shifted the suture site, contributing to score fluctuations despite stable morphology.

The minimal PD controller used VAQA score as the sole feedback variable, with force reserved for 10 N safety threshold monitoring. This design tests whether visual state alone provides sufficient information for traction control. State 3 achieved 100\% success across 16 trials, demonstrating that VAQA score contains adequate information for feedback regulation at the clinically relevant target. The lower success rate at state 2 was associated with the biomechanical characteristics of the low-stiffness regime. Small traction increments produced rapid state transitions, and the fixed-gain PD controller required a faster response to track these changes reliably. State 3 occupies the mechanical transition zone where tissue stiffness increases 6-fold from state 2, providing a more stable target for feedback regulation.

Manual tightening showed greater variability in stopping points, reflecting individual surgeon judgment and hand control. VAQA-PD trajectories converged consistently to the target boundary with narrower variance. Visual feedback enabled reproducible regulation to surgeon-defined targets independent of operator variability.

On postoperative day 7, state 3 wounds resembled manually tightened wounds, whereas state 2 wounds showed crusting and reparative tissue after incomplete apposition, and states 4 and 5 showed swelling, palpable induration, and suture indentations. These observations are consistent with state 3 as the appropriate intraoperative apposition target.

\subsection{Clinical and Engineering Implications of the Ordered State Framework}\label{clinical-and-engineering-implications-of-the-ordered-state-framework}

Binary endpoint classification (adequate/inadequate) discards intermediate information that surgeons use to guide tightening decisions. The six-level framework preserves these intermediate stages---under-tightened (states 0-2), appropriate (state 3), and over-tightened (states 4-5)---each corresponding to observable morphological features. The controller uses the current VAQA score and target interval to regulate traction.

Each state encodes observable features---edge contact, suture embedding, tissue compression---that map directly to control targets. Target states define set-point intervals; the controller regulates traction based on current state estimates. This ordered representation retains the intermediate stages that surgeons monitor during manual tightening and provides graded information for feedback control.

State definitions use observable visual criteria---edge contact, alignment, suture embedding, tissue deformation---that show broad applicability across tissue types. Transfer to porcine liver required no modification of the core state definitions, though recognizer retraining and minor adjustments to visual feature interpretation were necessary due to differences in tissue appearance. The underlying state structure remained valid across tissue types.

\subsection{Limitations and Future Work}\label{limitations-and-future-work}

The tightening process follows a continuous morphological transition, and the boundaries between neighboring states require expert surgical judgment during annotation. Multi-surgeon consensus addresses inter-rater variability, but the framework assumes surgical judgment as ground truth. Validation covered rabbit skin and porcine liver; human tissue will require recognizer retraining due to visual domain shifts, though state definitions should transfer. Experiments used linear incisions with interrupted sutures; curved wounds, continuous suturing, and multilayer closure remain to be evaluated.

Future work should evaluate the framework in human tissue with appropriate clinical protocols and institutional approvals, extend recognition to diverse wound types and suture configurations, integrate force feedback for adaptive control, and examine the relation between intraoperative visual states and long-term healing outcomes.

\section{Conclusion}\label{conclusion}

We established a surgeon-defined visual state framework for automated suture tightening and validated it through computational recognition, mechanical correlation, and closed-loop control. Independent in vivo testing confirmed high recognition accuracy across individuals. Visual states progressed along the mechanical response but overlapped substantially in force and stiffness, confirming that morphological assessment adapts to tissue variation in ways that fixed mechanical thresholds cannot. Feedback control using visual state alone achieved 100\% success at the clinically relevant target, establishing that the framework supports robotic tightening without subject-specific force calibration. The ordered state structure preserves the intermediate stages surgeons monitor during manual closure and connects clinical judgment to robotic control targets. This establishes a pathway for translating surgical visual judgment into quantitative control targets for autonomous systems.

\section*{Data Availability}
Following publication, RSST will be released with de-identified images, wound and suture ROIs, surgeon-assigned frame-level states, sequence identifiers, and sequence-level assignments for all ten-fold cross-validation splits.

\end{document}